\documentclass[lettersize,journal]{IEEEtran}
\usepackage{amsmath,amsfonts,amssymb}
\usepackage{algorithmic}
\usepackage{algorithm}
\usepackage{amsthm}
\usepackage{array}
\usepackage[caption=false]{subfig}
\usepackage{textcomp}
\usepackage{stfloats}
\usepackage{url}
\usepackage{verbatim}
\usepackage{xcolor} 
\usepackage{empheq}
\usepackage{graphicx}
\usepackage[noadjust]{cite}
\usepackage[thinc]{esdiff}
\newtheorem{theorem}{Theorem}

\begin{document}

\title{Age of Information in Updating Systems With Unreliable Parallel Servers}

\author{\IEEEauthorblockN{
	Aresh Dadlani, {\em Senior Member, IEEE}, 
    Muthukrishnan Senthil\,Kumar, {\em Member, IEEE}, 
    \\Omid Ardakanian, {\em Member, IEEE},
    and
	Ioanis Nikolaidis, {\em Member, IEEE}
    \thanks{A.~Dadlani is with the School of Computing Sciences and Mathematics, Mount Royal University, Calgary, AB T3E 6K6, Canada (email: adadlani@mtroyal.ca).}%
    \thanks{M. S.~Kumar is with the Department of Applied Mathematics and Computational Sciences, PSG College of Technology, Coimbatore 641004, India (e-mail: msk.amcs@psgtech.ac.in).}%
    \thanks{O.~Ardakanian and I.~Nikolaidis are with the Department of Computing Science, University of Alberta, Edmonton, AB T6G 2E8, Canada  (e-mail: ardakanian@ualberta.ca; nikolaidis@ualberta.ca).}
    }
}

\maketitle

\begin{abstract}
\fontdimen2\font=0.66ex
Parallel-path dispatch can improve data freshness~in real-time systems, but link outages and out-of-order deliveries complicate age-of-information (AoI) analysis. This work studies a single-source $\mathrm{M}/\mathrm{M}/c$ system in which each time-stamped~update enters a shared FCFS queue, and is assigned to~one of~the~$c$ homogeneous servers with independent exponential failure and repair processes. An interrupted update returns to the head~of the queue for reassignment. We formulate the joint queue-reliability dynamics as a quasi-birth-death process and obtain~its stationary distribution using the matrix-geometric method. A~Markov-renewal analysis of informative departures then yields exact average and mean peak AoI expressions for $c=2$, with an~extension to arbitrary~$c$. Simulation results validate the analysis~and quantify age gains from redundancy under different failure and repair regimes.
\end{abstract}

\raggedbottom
\section{Introduction}
\label{intro}
\fontdimen2\font=0.66ex
Timely knowledge of physical processes is essential for~real-time monitoring and control in industrial Internet of Things (IoT), connected transportation, environmental sensing,~and edge-assisted automation. Age of information (AoI)~\cite{Kaul2012} measures the time elapsed since the generation of the freshest update at a monitor, while peak AoI (PAoI)~\cite{Costa2016} measures~the~age immediately before an informative delivery. Parallel-path dispatch can improve freshness through resource pooling, but different updates may complete out of generation order, and obsolete completions do not reduce AoI~\cite{Kam2016}. This makes multi-server AoI analysis more~challenging than conventional delay analysis.


AoI under reliable parallel transmission has been studied under several architectures, where distinct updates may be served concurrently on different paths, but the same update~is never replicated across paths. Shared-queue $\mathrm{M}/\mathrm{M}/2$~and $\mathrm{M}/\mathrm{M}/\infty$ path-diversity models accounting for out-of-order deliveries were investigated in~\cite{Kam2016}. Independent zero-wait dual queues were analyzed using stochastic hybrid systems and embedded Markov chains~\cite{Chen2023,Chen2023b}, with the latter deriving both average~AoI (AAoI) and mean PAoI. Exact AoI and PAoI distributions were derived for a generate-at-will dual-server system under~zero-wait and freeze/preempt policies~\cite{Akar2025}. More recently,~a common-pool parallel blocking system was studied through homogeneous $\mathrm{M}/\mathrm{M}/n/n$ and heterogeneous $\mathrm{M}/\mathrm{M}/2/2$ models~\cite{Chen2025a}. All these works assume continuously available servers. Moreover, the zero-wait dual-server models in~\cite{Kam2016,Chen2023,Chen2023b,Akar2025} have~no common waiting buffer, while~\cite{Chen2025a} admits no waiting packets.


Continuous link availability is unrealistic in wireless and edge networks, where blockage, fading, energy outages, faults, or software recovery may disrupt links or processors. For~a single unreliable server, \cite{Kumar2023} derived AAoI in a multi-source $\mathrm{M}/\mathrm{G}/1$ queue with active failures and general repair times. Unreliable tandem queues were studied in~\cite{SenthilKumar2025} for two-node $\mathrm{M}/\mathrm{M}/1$ and multi-node $\mathrm{M}/\mathrm{G}/1$ systems. A bufferless discrete-time $\mathrm{Ber}/\mathrm{Geo}/1/1$ system with \textsc{On-Off} service was analyzed in~\cite{Zeng2025}, while~\cite{Liu2026} considered \textsc{On-Off} interruptions in a~dual-queue system. To the best of our knowledge, no~prior work jointly models a common infinite first-come-first-served (FCFS) queue, multiple unreliable parallel servers, and out-of-order departures. This combination matters because a common dispatcher can assign queued updates to any available server after failures or repairs, coupling queue occupancy,~server~availability, and freshness. Consequently, scaling the nominal service rate by availability generally fails to preserve the~interrupted service distribution or its AoI dependence.


Motivated by this gap, we study a single-source $\mathrm{M}/\mathrm{M}/c$~system in which Poisson updates enter a common FCFS queue feeding $c$ parallel servers. Each server independently alternates between operational and failed states with exponential failure and repair times. First, we~formulate the joint queue-length~and server-availability process as a quasi-birth-death (QBD) chain, derive its matrix-geometric stationary distribution, and establish the stability~condition. Second, for $c=2$ servers, we~construct a Markov-renewal model at informative departure epochs and~derive exact AAoI and mean PAoI expressions. Third,~simulations validate the analysis and limiting cases and quantify how failure-repair dynamics affect the age gains.
\begin{figure}[!t]
	\centering
	\includegraphics[width=1\linewidth]{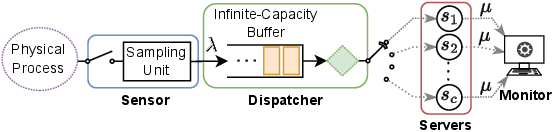}
	\vspace{-0.7cm}
	\caption{The single-source M/M/$c$ updating system with a common queue and $c$ unreliable parallel transmission servers.}
	\label{figure1}
\end{figure}


\section{System Model} 
\label{sec:system_model}
\fontdimen2\font=0.58ex
As depicted in Fig.~\ref{figure1}, we consider a monitoring system~comprising a status-update source, a dispatcher with a common infinite capacity queue, $c$ parallel transmission servers, and~a remote monitor. The source observes a physical process and generates time-stamped updates at epochs $\{G_k\}$ according to~a Poisson process with rate $\lambda$. New updates join the queue~tail, and the dispatcher immediately assigns each head-of-line (HoL) update to one arbitrary idle server under FCFS.~The servers may represent parallel paths, concurrently usable orthogonal~channels, network interfaces, or edge processors. They are~statistically identical, and each update requires an independent exponentially~distributed amount of active service with rate~$\mu$. The arrival, service, and reliability processes are mutually~independent.

To model temporary communication outages, each server~independently alternates between operational and failed states. Let $J_i(t)\in\{0,1\}$ denote the state of server $i$, with $J_i(t)=1$~indicating that it is operational. Failures and repairs occur~at rates $\beta$ and $\gamma$, respectively, yielding stationary availability $a=\gamma/(\beta+\gamma)$. Failures may occur while a server is busy or idle. Upon a busy-server failure, the interrupted update retains its original time stamp and immediately returns to the HoL for reassignment to any operational idle server. Failures cause no packet loss and do not preempt other ongoing transmissions. A repaired server immediately becomes available for dispatch. The outage processes are exogenous and independent of the queue state and dispatcher actions. The~failure-return mechanism is a single-copy reassignment policy rather than packet replication. State detection is instantaneous, and sensing, switching, and control-signaling delays are assumed to be negligible. 


Let $N(t)$ denote the total number of updates waiting or being served at time $t$, and let $U(t)=\sum_{i=1}^{c}J_i(t)$ be the number of operational servers. Under work-conserving dispatching, $\min\{N(t),U(t)\}$ updates are in service. By exponential memorylessness, the joint process $\Phi(t)=\bigl(N(t),U(t)\bigr)$ is a CTMC on $\mathcal{S}=\{(n,u):n\geq0,\;0\leq u\leq c\}$. When $\Phi(t)=(n,u)$,~an update arrives at rate $\lambda$, a service completion occurs at aggregate rate $\mu\min\{n,u\}$, an operational server fails at rate $u\beta$, and a failed server is repaired at rate $(c-u)\gamma$. Since arrivals and departures change the queue level by~one while failure and repair events only change the server availability state, $\Phi(t)$ has a level-dependent QBD structure, with~the~stability condition:
\begin{equation}
    \rho\triangleq\frac{\lambda}{c\mu a}
    =\frac{\lambda(\beta+\gamma)}{c\mu\gamma}<1.
\label{eq:stability_condition}
\end{equation}

Let $D_k$ denote the departure time of update $k$. In steady state, let $G^{\star}(t) \triangleq\max\{G_k:D_k\leq t\}$ be the generation time of the freshest update delivered by time $t$. The instantaneous AoI at the monitor is thus, given as~\cite{Yates2021}:
\begin{equation}
    \Delta(t)=t-G^{\star}(t). 
    \label{eq:instantaneous_aoi}
\end{equation}
A departure at $D_k$ is \emph{informative} if $G_k>G^{\star}(D_k^-)$, in~which case it resets the AoI to $D_k-G_k$. Otherwise, the update is obsolete and departs without changing the monitor's information. Over a time horizon of $T>0$, the AAoI is~\cite{Yates2019}:
\begin{equation}
    \overline{\Delta} = \lim_{T\rightarrow\infty} \frac{1}{T} \mathbb{E}\!\left[ \int_{0}^{T}\Delta(t)\,\mathrm{d}t \right]. 
    \label{eq:average_aoi}
\end{equation}

To define PAoI, let $\tau_m$ and $K_m$ denote the epoch and update index of the $m$-th informative departure, respectively. The post-departure age and inter-informative departure time~are $Z_m=\tau_m-G_{K_m}$ and $Y_m=\tau_m-\tau_{m-1}$. For an event averaged over $M$ successive informative departures, the PAoI before the $m$-th departure and its mean are~\cite{Costa2016}:\vspace{-0.2em}
\begin{subequations}
    \label{eq:paoi_metrics}
    \begin{empheq}[left=\empheqlbrace]{align}
        \Delta_m^{\mathrm p}
        &=\Delta(\tau_m^-)=Z_{m-1}+Y_m,
        \label{eq:peak_aoi}\\
        \overline{\Delta}^{\mathrm p}
        &=\lim_{M\rightarrow\infty}
        \frac{1}{M}
        \mathbb E\!\left[
            \sum_{m=1}^{M}\Delta_m^{\mathrm p}
        \right].
        \label{eq:mean_paoi}
    \end{empheq}
\end{subequations}

\section{AoI under Unreliable Parallel Servers}
\label{sec:AoIanalysis}
\fontdimen2\font=0.58ex
The process $\Phi(t)$ characterizes the queue-length and server-availability dynamics, but it does not identify the packet~freshness ordering. In this section, we first obtain the stationary~distribution of $\Phi(t)$~and then augment the departure epoch~state with the required~freshness information to derive the age~metrics.\vspace{-0.3em}

\subsection{Queue Occupancy and Stability}
\label{subsec:aoi_occupancy}
\fontdimen2\font=0.58ex
Let $\boldsymbol{\pi}_n \triangleq (\pi_{n,0},\ldots,\pi_{n,c})$, where $\pi_{n,u}$ is the stationary probability of $\Phi(t)=(n,u)$. With states ordered as $\{0,\ldots,c\}$, let $\mathbf H\triangleq[H_{u,v}]_{u,v=0}^{c}$ denote the $(c+1) \times(c+1)$ generator of $U(t)$, where:\vspace{-0.2em}
\begin{equation}
H_{u,v}=
    \begin{cases}
     u\beta,        & v=u-1, \,\,\,\, 1\leq u\leq c,\\
    (c-u)\gamma,    & v=u+1, \,\,\,\, 0\leq u<c,\\
    -\bigl[u\beta+(c-u)\gamma\bigr],    & v=u, \qquad\,\, 0\leq u\leq c,\\
    0,      & \text{otherwise}.
    \end{cases}
\label{eq:aoi_availability_generator}
\vspace{-0.2em}
\end{equation}
Furthermore, let $\mathbf D_n \triangleq \mu\operatorname{diag} \{\min(n,u):u=0,\ldots,c\}$. By partitioning the infinitesimal generator $\mathbf Q_{\Phi} \triangleq [\mathbf Q_{n,m}]_{n,m\geq0}$ of $\Phi(t)$ according to the occupancy levels, where $\mathbf Q_{n,m}$ denotes the transition block from level $n$ to level $m$, we get:\vspace{-0.1em}
\begin{equation}
    \mathbf Q_{n,m}=
    \begin{cases}
        \lambda\mathbf I,   & m=n+1,    \quad n\geq0,\\
        \mathbf D_n,        & m=n-1,    \quad n\geq1,\\
        \mathbf H-\lambda\mathbf I-\mathbf D_n, & m=n,  \quad n\geq0,\\
        \mathbf 0,          & \text{otherwise},
    \end{cases}
\label{eq:aoi_qbd_blocks}
\vspace{-0.1em}
\end{equation}
Here, the elements of $Q_{n,m}$ and the identity matrix $\mathbf I$ are both of order $(c+1)$. Since the stationary mean~number of operational servers is $\mathbb E[U]=ca$, the saturated mean completion rate is $c\mu a$. Hence, the QBD drift condition reduces to~\eqref{eq:stability_condition}.

For $c=2$, when $u$ servers are operational, failures decrease the phase to $u-1$ at rate $u\beta$, whereas repairs increase it to $u+1$ at rate $(2-u)\gamma$. This yields:
\begin{subequations}
\label{eq:aoi_two_server_matrices}
\begin{empheq}[left=\empheqlbrace]{align}
\mathbf H
&=
\begin{bmatrix}
-2\gamma & 2\gamma & 0\\
\beta & -(\beta+\gamma) & \gamma\\
0 & 2\beta & -2\beta
\end{bmatrix},
\label{eq:aoi_two_server_H}\\[1mm]
\mathbf D &\triangleq\mathbf D_2 =\mu\operatorname{diag}(0,1,2).
\label{eq:aoi_two_server_D}
\end{empheq}
\end{subequations}

For every level $n\geq2$, there are enough updates to occupy all operational servers. Thus, conditional on $U(t)=u$,~completions occur at aggregate rate $u\mu$, as represented by $\mathbf D$.~At~the boundary level $n=1$, at most one server can be~busy, thus giving $\mathbf D_1=\mu\operatorname{diag}(0,1,1)$. Since the transition blocks~are independent of $n$ for $n\geq2$, the QBD is level-homogeneous beyond the boundary.~The stationary balance equation at each~such level is therefore, given by:\vspace{-0.1em}
\begin{equation}
\boldsymbol{\pi}_{n-1}\lambda\mathbf I
+\boldsymbol{\pi}_n
 (\mathbf H-\lambda\mathbf I-\mathbf D)
+\boldsymbol{\pi}_{n+1}\mathbf D
=\mathbf0,\qquad n\geq2.
\label{eq:aoi_interior_balance}
\end{equation}
As such, the stationary tail admits the matrix-geometric form:
\begin{equation}
    \boldsymbol{\pi}_n = \boldsymbol{\pi}_1\mathbf R^{n-1}, \qquad n\geq1,
\label{eq:aoi_stationary_tail}
\end{equation}
where $\mathbf R$ is the decay of the stationary probabilities across successive occupancy levels~\cite{Latouche1993}. Substituting \eqref{eq:aoi_stationary_tail} into~\eqref{eq:aoi_interior_balance} yields:
\begin{equation}
\lambda\mathbf I
+\mathbf R(\mathbf H-\lambda\mathbf I-\mathbf D)
+\mathbf R^2\mathbf D
=\mathbf0.
\label{eq:aoi_rate_matrix}
\end{equation}
The relevant rate matrix $\mathbf{R}$ \cite{Latouche1993} is the minimal non-negative solution of \eqref{eq:aoi_rate_matrix}. Under \eqref{eq:stability_condition}, its spectral radius is less than one, thereby ensuring convergence of the matrix-geometric tail.

We now determine the boundary vectors $\boldsymbol{\pi}_0$ and $\boldsymbol{\pi}_1$. The first two equations below impose stationary balance at levels~$0$ and $1$, respectively. At level $1$, substituting $\boldsymbol{\pi}_2=\boldsymbol{\pi}_1\mathbf R$~accounts for
transitions from level $2$. The final equation normalizes the stationary probabilities:
\begin{subequations}
\label{eq:aoi_boundary_balance}
\begin{empheq}[left=\empheqlbrace]{align}
\boldsymbol{\pi}_0(\mathbf H-\lambda\mathbf I)
+\boldsymbol{\pi}_1\mathbf D_1
&=\mathbf0,
\label{eq:aoi_boundary_level_zero}\\
\lambda\boldsymbol{\pi}_0
+\boldsymbol{\pi}_1
\bigl(\mathbf H-\lambda\mathbf I-\mathbf D_1
+\mathbf R\mathbf D\bigr)
&=\mathbf0,
\label{eq:aoi_boundary_level_one}\\
\boldsymbol{\pi}_0\mathbf1
+\boldsymbol{\pi}_1
(\mathbf I-\mathbf R)^{-1}\mathbf1
&=1.
\label{eq:aoi_boundary_normalization}
\end{empheq}
\end{subequations}

\subsection{Marked Packet Representation}
\label{subsec:aoi_marking}
\fontdimen2\font=0.58ex
To evaluate the AAoI, consider the stationary system at time zero. We label all packets already present as old ($\mathrm O$) and all subsequent arrivals as fresh ($\mathrm F$). Let $T_{\mathrm F}$ denote the time until the first fresh packet departs. For $x>0$, the event $T_{\mathrm F}>x$ means that no packet generated after time zero has reached~the monitor by time $x$. Therefore, using stationarity,
\begin{equation}
    \Pr\{T_{\mathrm F}>x\}  =\Pr\{\Delta(x)>x\} =\Pr\{\Delta(0)>x\}.
\label{eq:aoi_forward_survival}
\end{equation}
Integrating~\eqref{eq:aoi_forward_survival} yields $\overline{\Delta}=\mathbb E[T_{\mathrm F}]$, which accounts for out-of-order deliveries
without assuming independence between $Z_{m-1}$ and $Y_m$.

For PAoI, a typical arriving packet $k$ is tagged as $\mathrm T$, while packets already present and subsequent younger arrivals are labeled $\mathrm O$ and $\mathrm Y$, respectively. The $\mathrm T$-packet is informative precisely when it departs before every $\mathrm Y$-packet. With this~event denoted by $\mathcal I_k$, its probability and success-weighted system time are
$p_{\mathrm I}\triangleq\Pr\{\mathcal I_k\}$ and $h_{\mathrm I}\triangleq\mathbb E[(D_k-G_k)\mathbf1_{\mathcal I_k}]$,~respectively. By rate conservation, the informative departure~intensity is $\lambda p_{\mathrm I}$. Hence, the stationary event averages satisfy:
\begin{equation}
\mathbb E[Y_m]=\frac{1}{\lambda p_{\mathrm I}},
\qquad
\mathbb E[Z_m]=\frac{h_{\mathrm I}}{p_{\mathrm I}}.
\label{eq:aoi_informative_averages}
\end{equation}
Combining~\eqref{eq:aoi_informative_averages} with the peak-age definition in~\eqref{eq:paoi_metrics} results in:
\begin{equation}
\overline{\Delta}^{\mathrm p}
=\frac{h_{\mathrm I}+\lambda^{-1}}{p_{\mathrm I}}.
\vspace{-0.2em}
\label{eq:aoi_mean_peak}
\end{equation}

\subsection{Departure Epoch Analysis}
\label{subsec:aoi_departure_analysis}

\subsubsection{Finite marked boundary}
Before the first $\mathrm F$ departure, only the first $c$ fresh arrivals can enter service. Selecting a later packet would require all retained $\mathrm F$ packets to occupy~the $c$ servers. The same argument permits retaining only the first $c$ younger arrivals before the first $\mathrm T$ or $\mathrm Y$ departure.

For $c=2$, let $n$ be the number of $\mathrm O$ packets and $r\in\{0,1,2\}$ count the retained $\mathrm F$ or $\mathrm Y$ packets. For $n<2$,~the~state is $s=(u,\mathcal B,w)$, where $\mathcal B$ is the multi-set of packet types in service and $w$ is their ordered waiting sequence. The~dispatch operation $\mathcal D(u,\mathcal B,w)$ moves HoL packets from $w$ to idle servers until either the queue is empty~or~all operational servers are busy. For $n\in\{0,1\}$ and $u,r\in\{0,1,2\}$, the~canonical states are:
\begin{subequations}
\label{eq:aoi_canonical_states}
    \begin{empheq}[left=\empheqlbrace]{align}
        \sigma_A(n,u,r) &=\mathcal D  (u,\varnothing,\mathrm O^n\mathrm F^r),
        \label{eq:aoi_canonical_state_A}\\
        \sigma_P(n,u,r) &=\mathcal D  (u,\varnothing,\mathrm O^n\mathrm T\mathrm Y^r).
    \label{eq:aoi_canonical_state_P}
    \end{empheq}
\end{subequations}

Starting from these states, arrivals append $\mathrm F$ or $\mathrm Y$ at rate~$\lambda$ while $r<2$, and repairs increase $u$ at rate $(2-u)\gamma$. Each packet in service completes at rate $\mu$ or experiences a server~failure at rate $\beta$. A busy failure removes that packet from service,~decreases $u$, and inserts it at the head of $w$. Idle~server failures~occur at rate $(u-|\mathcal B|)\beta$. The dispatch operation is applied after every event.

An $\mathrm O$-packet completion remains within the transient state space. An $\mathrm F$-packet completion absorbs the AAoI CTMC, whereas $\mathrm T$- and $\mathrm Y$-packet completions produce successful~and unsuccessful absorption, respectively, in the PAoI CTMC. These rules yield transient sub-generators $\mathbf S_A$ and $\mathbf S_P$ with 22 and 28 states, respectively, when all rates are positive. Let~$\mathbf r_{\mathrm T}$ contain the $\mathrm T$-completion rates, equal to $\mu$ in states where the tag is in service and zero otherwise. First-step analysis gives:
\begin{equation}
    (-\mathbf S_A)\mathbf t_A = \mathbf1, \quad 
    (-\mathbf S_P)\boldsymbol{\eta}=\mathbf r_{\mathrm T},\quad
    (-\mathbf S_P)\boldsymbol{\zeta}=\boldsymbol{\eta}.
\label{eq:aoi_boundary_moments}
\end{equation}
Here, $\mathbf t_A$, $\boldsymbol{\eta}$, and $\boldsymbol{\zeta}$ contain the mean stopping times, success probabilities, and success-weighted stopping times, respectively. Selecting their entries at the canonical states in~\eqref{eq:aoi_canonical_states} forms the nine-dimensional vectors $\mathbf m_n$, $\mathbf p_n$, and $\mathbf h_n$ for $n=\{0,1\}$, ordered by $(u,r)=(0,0),(0,1),\ldots,(2,2)$.
\vspace{0.8em}

\begin{figure*}[!t]
\centering
\includegraphics[width=2.055\columnwidth]{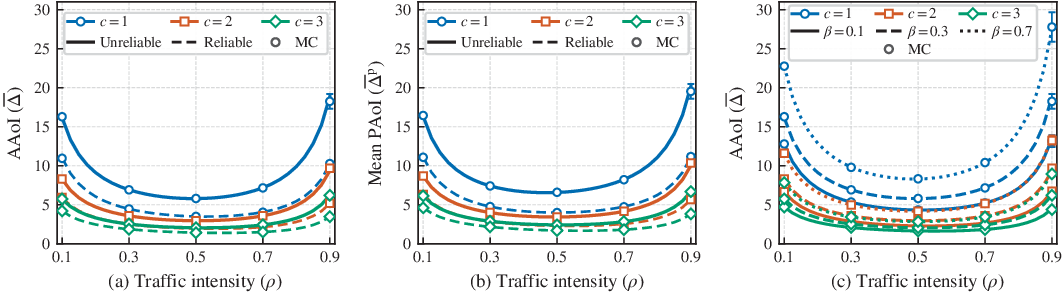}
\vspace{-1.6em}
\caption{Exact and simulated (a) AAoI and (b) mean PAoI versus $\rho$ for $c\in\{1,2,3\}$, with $\beta=0.3$ and reliable baselines ($\beta=0$), and (c) AAoI for $\beta\in\{0.1,0.3,0.7\}$. Here, $\mu=1$, $\gamma=0.7$, and $\lambda$ is adjusted to obtain $\rho$. Lines denote exact results, and markers denote simulations with $95\%$ CIs.}
\label{fig:val2}
\end{figure*}
\subsubsection{Departures Under Backlogged Transmission}
When $n\geq2$ old packets remain, every operational server serves an $\mathrm O$-packet until the next old departure. Hence, $n$ counts the packets rather than the total occupancy. Let $\boldsymbol{\Lambda}=[\Lambda_{r,s}]_{r,s=0}^{2}\in\mathbb R^{3\times3}$ be the generator of the capped arrival counter, where $\Lambda_{r,r}=-\lambda$ and $\Lambda_{r,r+1}=\lambda$ for $r=\{0,1\}$, and all other entries are zero. Using $\otimes$ for the Kronecker product, we define $\mathbf D_h \triangleq\mathbf D\otimes\mathbf I_3$, $\mathbf T\triangleq\mathbf D_h-\mathbf H\otimes\mathbf I_3 -\mathbf I_3\otimes\boldsymbol{\Lambda}$, $\mathbf K\triangleq\mathbf T^{-1}\mathbf D_h$, $\mathbf L\triangleq\mathbf T^{-1}\mathbf K$, and $\mathbf g\triangleq\mathbf T^{-1}\mathbf1$. The joint kernel of the next old-departure time~and phase is $e^{-\mathbf Tt}\mathbf D_h\,dt$. Hence, $\mathbf K$, $\mathbf L$, and $\mathbf g$ are the departure-phase transition matrix, its first time-moment matrix, and the mean departure-time vector, respectively. Conditioning on this departure (for $n\geq2$) gives:
\begin{equation}
\mathbf m_n=\mathbf g+\mathbf K\mathbf m_{n-1},\,\,\,
\mathbf p_n=\mathbf K\mathbf p_{n-1},\,\,\,
\mathbf h_n=\mathbf K\mathbf h_{n-1}
+\mathbf L\mathbf p_{n-1}.
\label{eq}
\end{equation}
The final term accounts for elapsed time weighted by eventual $\mathrm T$-packet success while preserving its dependence on the departure phase.\vspace{-0.2em}

\subsection{Exact Age Expressions (for $c=2$)}
\label{subsec:aoi_exact_results}
\fontdimen2\font=0.58ex
Let $\mathbf E\triangleq\mathbf I_3\otimes[1\;0\;0] \in\mathbb R^{3\times9}$ denote the $r=0$ component for each availability state. The matrices $\mathbf C$ and $\mathbf W$ satisfy:
\begin{equation}
\mathbf C=\mathbf E+\mathbf R\mathbf C\mathbf K,\qquad
\mathbf W=\mathbf R\mathbf C\mathbf L+\mathbf R\mathbf W\mathbf K.
\label{eq:aoi_stein_equations}
\end{equation}
Both solutions are unique because $\mathbf R$ has spectral radius less than one and $\mathbf K$ is stochastic. Theorem~\ref{thm:aoi_two_server} postulates the expressions for AAoI and mean PAoI in closed forms.
\begin{theorem}[Exact AAoI and mean PAoI]
\label{thm:aoi_two_server}
For the stable two-server system, the stationary age measures are given by:\\
\begin{subequations}
\label{eq:aoi_exact_two_server}
\begin{empheq}[left=\empheqlbrace]{align}
\overline{\Delta} &=
\begin{aligned}[t]
    &\boldsymbol{\pi}_0\mathbf E\mathbf m_0 +\boldsymbol{\pi}_1\mathbf C\mathbf m_1 +\boldsymbol{\pi}_1\mathbf R (\mathbf I-\mathbf R)^{-1}\mathbf C\mathbf g
\end{aligned},
\label{eq:aoi_exact_two_server_a}\\
p_{\mathrm I}
&=\boldsymbol{\pi}_0\mathbf E\mathbf p_0
+\boldsymbol{\pi}_1\mathbf C\mathbf p_1,
\label{eq:aoi_exact_two_server_b}\\
h_{\mathrm I}
&=\boldsymbol{\pi}_0\mathbf E\mathbf h_0
+\boldsymbol{\pi}_1
\bigl(\mathbf C\mathbf h_1+\mathbf W\mathbf p_1\bigr).
\label{eq:aoi_exact_two_server_c}
\end{empheq}
\end{subequations}
with $\overline{\Delta}^{\mathrm p}$ obtained
from~\eqref{eq:aoi_mean_peak}.
\end{theorem}

\begin{proof}
    Stationarity, together with PASTA for the tagged arrival, gives $\overline{\Delta}$, $p_{\mathrm I}$, and $h_{\mathrm I}$ by averaging $\mathbf m_n$, $\mathbf p_n$, and $\mathbf h_n$, respectively, with weights $\boldsymbol{\pi}_n\mathbf E$. For $n=1+j$, iterating~\eqref{eq} and using~\eqref{eq:aoi_stationary_tail} shows that the common coefficient of the~boundary vectors is:
    \begin{equation}
        \widetilde{\mathbf C} =\sum_{j=0}^{\infty}\mathbf R^j\mathbf E\mathbf K^j.
    \label{eq:aoi_tail_sum}
    \end{equation}
    Index shifting gives $\widetilde{\mathbf C} =\mathbf E+\mathbf R\widetilde{\mathbf C}\mathbf K$. Therefore, $\widetilde{\mathbf C}=\mathbf C$ by the uniqueness of~\eqref{eq:aoi_stein_equations}. Similarly, the coefficient of $\mathbf p_1$ generated by the $\mathbf L\mathbf p{n-1}$ terms satisfies $\widetilde{\mathbf W} =\mathbf R\mathbf C\mathbf L +\mathbf R\widetilde{\mathbf W}\mathbf K$, and~thus, $\widetilde{\mathbf W}=\mathbf W$. The remaining AAoI tail contribution is:
    \begin{equation}
        \begin{aligned}
            \sum_{j=0}^{\infty}\mathbf R^j\mathbf E \sum_{\ell=0}^{j-1}\mathbf K^\ell\mathbf g 
            &\,\,= \sum_{\ell=0}^{\infty} \mathbf R^{\ell+1}(\mathbf I-\mathbf R)^{-1} \mathbf E\mathbf K^\ell\mathbf g\\
            &\,\,= \mathbf R(\mathbf I-\mathbf R)^{-1}\mathbf C\mathbf g,
        \end{aligned}
        \label{eq:aoi_elapsed_time_tail}
    \end{equation}
    Adding the level-zero contributions yields~\eqref{eq:aoi_exact_two_server_a}, and~\eqref{eq:aoi_mean_peak} gives the mean PAoI from $p_{\mathrm I}$ and $h_{\mathrm I}$.
\end{proof}

\subsection{Extension to arbitrary $c$ and Limiting Cases}
\label{subsec:aoi_extension}
\fontdimen2\font=0.66ex
The construction uses $(c+1)^2$ departure phases and finite boundary states with $\{0,\ldots,c-1\}$ $\mathrm{O}$-packets. The occupancy tail becomes $\boldsymbol{\pi}_n= \boldsymbol{\pi}_{c-1}\mathbf R^{n-c+1}$ for $n\geq c-1$, with $\mathbf D=\mathbf D_c$ in~\eqref{eq:aoi_rate_matrix}. The corresponding age expressions follow from~\eqref{eq:aoi_exact_two_server} by replacing each $\boldsymbol{\pi}_0\mathbf E\mathbf v_0$ with $\sum_{n=0}^{c-2}\boldsymbol{\pi}_n\mathbf E\mathbf v_n$ and each boundary pair
$(\boldsymbol{\pi}_1,\mathbf v_1)$ with $(\boldsymbol{\pi}_{c-1},\mathbf v_{c-1})$, where~$\mathbf v\in\{\mathbf m,\mathbf p,\mathbf h\}$. The term corresponding to the accumulated time likewise uses $\boldsymbol{\pi}_{c-1}$. Here, $\boldsymbol{\Lambda}$ counts arrivals up to $c$, $\mathbf E=\mathbf I_{c+1}\otimes[1\;0\;\cdots\;0]$, and empty sums~are zero.

For $\beta=0$, the stationary process is confined to $U=c$,~preserving the reliable common-buffer $\mathrm M/\mathrm M/c$ system. With fixed $\beta$, the same limit follows as $\gamma\rightarrow\infty$. For $c=1$,~departures preserve the generation order and $p_{\mathrm I}=1$. Defining $\delta \triangleq \beta+\gamma$, along with stationary occupancy-moment relations and Little's law, we get:
\begin{equation}
\overline{\Delta}^{\mathrm p}
=\frac{1}{\lambda}
+\frac{\delta^2+\mu\beta}
{\delta(\mu\gamma-\lambda\delta)}.
\label{eq:aoi_single_unreliable_peak}
\end{equation}
This expression includes failures occurring while the server is idle. Also, when $\beta=0$, the results reduce to the standard~expressions reported in~\cite{Kaul2012} and \cite{Costa2016}.

\section{Simulation Results}
\label{sec:sim}
\fontdimen2\font=0.58ex
In this section, we evaluate the age performance of the unreliable parallel-server system and validate the analytical results through Monte Carlo~(MC)~simulations with $95\%$~confidence intervals (CIs). Each point is averaged over eight runs of duration $1.5\times10^{5}/\mu$, following a $10^{3}/\mu$ warm-up period. All evaluations are benchmarked against the reliable common-queue system ($\beta=0$) reported in~\cite{Kam2016}. Unless stated otherwise, $\mu=1$.

\figurename~\ref{fig:val2} compares the exact and simulated AAoI and mean PAoI over $\rho\in[0.1,0.9]$ for $c\in\{1,2,3\}$. Figs.~\ref{fig:val2}(a) and~\ref{fig:val2}(b) use $\beta=0.3$ and $\gamma=0.7$ and include reliable server baselines ($\beta=0$) at the same normalized load. The MC~estimates closely follow the exact curves, with a maximum relative~discrepancy of $3.51\%$ near $\rho=0.9$, thereby numerically corroborating~Theorem~\ref{thm:aoi_two_server} and its arbitrary-$c$ extension. Both metrics initially~decrease as more frequent updates reduce the age, but rise near the stability boundary as queuing delay dominates. At $\rho=0.5$,~increasing $c$ from~two~to three reduces the AAoI and mean PAoI by $30.5\%$ and $29.4\%$, respectively. At the same operating point, unreliability increases these metrics above their respective baselines by $51.8\%$ and $49.9\%$ for $c=2$,~but by only $44.2\%$ and $42.5\%$~for $c=3$, making it apparent that redundancy also narrows the reliability penalty. \figurename~\ref{fig:val2}(c) further compares different failure rates at matched $\rho$, where $\lambda=\rho c\mu\gamma/(\beta+\gamma)$. At $\rho=0.5$, increasing~$\beta$ from $0.1$ to $0.7$ raises the AAoI by approximately $92\%$, $82\%$, and $73\%$~for $c=1,2,3$, respectively, revealing that server redundancy mitigates the freshness penalty of failures.


\begin{figure*}[!t]
\centering
\includegraphics[width=2.055\columnwidth]{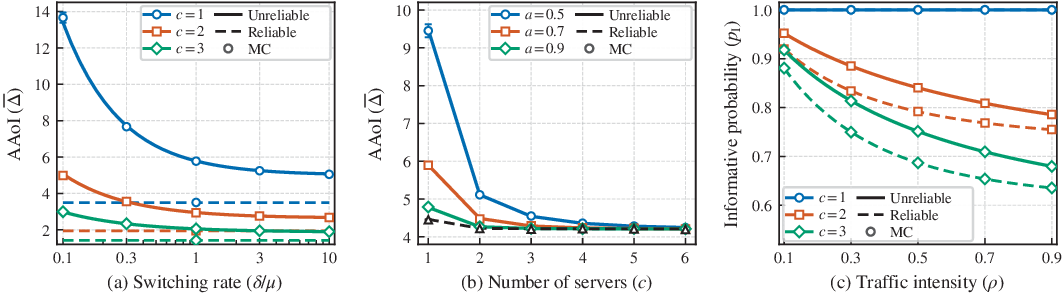}
\vspace{-1.6em}
\caption{Complementary effects of server dynamics and redundancy. (a) AAoI versus the normalized switching rate
$\delta/\mu$, where $\delta=\beta+\gamma$, at fixed $a=0.7$ and $\rho=0.5$, (b) AAoI versus the number of
servers at fixed $\lambda=0.3$ for different availabilities, and (c) informative departure probability versus $\rho$. Lines denote exact results, and markers denote simulations with $95\%$ CIs.}
\label{fig:val3}
\end{figure*}
\figurename~\ref{fig:val3} highlights three effects beyond the traffic load trends. In \figurename~\ref{fig:val3}(a), the server availability $a=\gamma/\delta=0.7$ and load $\rho=0.5$ are fixed while the switching rate $\delta=\beta+\gamma$ is varied. Increasing $\delta/\mu$ from $0.1$ to $10$ reduces the AAoI by $62.1\%$, $47.1\%$, and $36.4\%$ for $c=1,2,3$, respectively. Thus, availability merely does not determine freshness because slow switching creates long, correlated outages that accumulate~updates, whereas rapid switching shortens these interruptions. The curves nevertheless remain above their reliable baselines because faster switching does not eliminate the $30\%$~downtime. \figurename~\ref{fig:val3}(b) shows diminishing returns from redundancy at fixed $\lambda=0.3$ and $\delta=1$. For $a=0.5$, adding the second server reduces the AAoI by $46.1\%$, while increasing~$c$ from two to six provides only a further $16.9\%$ reduction. It is also evident that for $a=0.9$,~the corresponding gains~fall to $10.7\%$ and $1.2\%$. Moreover, all curves approach the reliable baseline as $c$ increases, indicating that redundancy primarily mitigates congestion due to outage and becomes less beneficial once the age is dominated by the update generation interval. Finally, \figurename~\ref{fig:val3}(c) quantifies the loss of informative departures caused by parallel service. While $p_{\mathrm I}=1$ for $c=1$,~it~drops with both $\rho$ and $c$. For instance, at $\rho=0.9$, $p_{\mathrm I}$ equals $0.785$ and $0.680$ for the unreliable $c=2$~and $c=3$~cases, respectively. These values slightly exceed the matched-$\rho$ reliable baselines ($0.755$ and $0.636$) because the unreliable system requires~smaller~$\lambda$, which reduces concurrent~updates and hence out-of-order obsolescence. Note that this increase in $p_{\mathrm I}$ should, therefore,~not be interpreted as an age improvement. 

\section{Conclusion}
\label{sec6}
\fontdimen2\font=0.58ex
This paper analyzed the AAoI and mean PAoI of a single common-buffer $\mathrm{M}/\mathrm{M}/c$ updating system with independently failing, repairable servers and out-of-order deliveries. A matrix-geometric formulation established the stability condition, while a departure-epoch construction yielded exact age expressions~for $c=2$ and an extension to arbitrary $c$ servers. Simulations~confirmed the analysis and showed that server failures increase both age metrics, while adding servers reduces this~adverse~effect, although each additional server provides a~smaller improvement. The results also showed that failure-repair dynamics and out-of-order deliveries influenced age beyond availability and traffic intensity. The model provides a basis~for jointly selecting update rates, redundancy, and recovery speed in systems with intermittent links or edge~servers. Future work will consider~correlated or partially observed outages, failure detection delays, and~adaptive age-aware dispatch and replication policies.


\bibliographystyle{IEEEtran}
\bibliography{IEEEabrv, myref}

\end{document}